\documentclass{aa}  

\usepackage{pkg}

\begin{document}

  \title{Joint FAST and VLA observations of J1351+0039: An isolated RELHIC candidate}

  \author{
    Alejandro Ben\'{i}tez-Llambay\inst{1}
    \and
    Rajeshwari Dutta\inst{2}
    \and
    Jin-Long Xu\inst{3,4}
    \and
    Francesco Turini\inst{1}
    \and
    Ming Zhu\inst{3,4}
    \and
    Chuan-Peng Zhang\inst{3,4}
    \and
    Michele Fumagalli\inst{1,5}
    }
    
  \institute{
        Dipartimento di Fisica G. Occhialini, Universit\`a degli Studi di Milano Bicocca, Piazza della Scienza, 3 I-20126 Milano MI, Italy. 
    \email{alejandro.benitezllambay@unimib.it} 
        \and 
        IUCAA, Postbag 4, Ganeshkhind, Pune 411007, India. 
        \and
        State Key Laboratory of Radio Astronomy and Technology, National Astronomical Observatories, Chinese Academy of Sciences, Beijing 100101, China. 
        \and
        Guizhou Radio Astronomical Observatory, Guizhou University, Guiyang 550000, China.
        \and
        INAF - Osservatorio Astronomico di Trieste, via G.B. Tiepolo 11, I-34143 Trieste, Italy
    }
   \date{Received Month date, year; accepted Month date, year}

\titlerunning{Joint FAST+VLA observations of J1351+0039}

\abstract{
        We present Karl G. Jansky Very Large Array D-configuration (VLA-D) $21\text{ cm}$ observations of J1351+0039, a nearby ($d = 3.6\text{ Mpc}$) isolated, optically dark, neutral hydrogen (\ion{H}{I}) cloud recently discovered with the Five-hundred-meter Aperture Spherical radio Telescope (FAST). The VLA-D observations independently confirm the FAST detection and reveal a compact, marginally resolved, dispersion-dominated \ion{H}{I} core peaking at $N_{\text{HI,peak}} \approx 2.08 \times 10^{19}\text{ cm}^{-2}$ ($\approx 5.1\sigma$). The core reaches an azimuthally averaged central column density of $N_{\text{HI}} = (1.72 \pm 0.35) \times 10^{19}\text{ cm}^{-2}$ and encloses $M_{\text{HI,VLA}} = (1.07 \pm 0.18) \times 10^5\,M_\odot$ within the $3.5\sigma$ contour ($R \approx 0.5\text{ kpc}$, $\approx 22\%$ of the total FAST mass, $M_{\text{HI,FAST}} = (4.89 \pm 0.45) \times 10^5\,M_\odot$), indicating that the remaining neutral gas resides in a smooth, lower-surface-brightness envelope extending to $R \approx 2\text{ kpc}$ (smeared to $R \sim 3\text{--}5\text{ kpc}$ by the $2\farcm9$ FAST beam). Using a Bayesian forward-modeling analysis, we demonstrate that the FAST and VLA-D radial profiles are naturally reconciled by differential beam convolution of a single Reionization-Limited \ion{H}{I} Cloud (RELHIC), namely an \ion{H}{I}-rich starless dark matter halo in hydrostatic equilibrium and in thermal equilibrium with the cosmic ultraviolet background. Combining both datasets substantially reduces the single-instrument mass--concentration degeneracy, constraining the host dark matter halo parameters to $M_{200} = 7.49^{+0.95}_{-1.00} \times 10^9\,M_\odot$ and $c_{200} = 5.72^{+2.26}_{-1.84}$ ($V_{\max} = 30.3 \pm 0.3\text{ km s}^{-1}$), with an intrinsic central column density of $N_{\text{HI,intr}} = 3.29^{+2.21}_{-1.31} \times 10^{19}\text{ cm}^{-2}$. While the inferred concentration lies $\sim 2\sigma$ below the median $\Lambda$CDM mass--concentration relation for field halos, it falls directly on the extrapolated locus of simulated starless RELHICs, establishing J1351+0039 as the strongest candidate to date for an isolated field RELHIC. Deep optical follow-up with the Hubble or James Webb Space Telescopes is required to rule out a fainter ($M_{\star} \lesssim 10^5$ $M_{\odot}$) stellar counterpart.

}


\maketitle

\section{Introduction}
\label{sec:intro}

A fundamental prediction of the $\Lambda$-Cold Dark Matter ($\Lambda$CDM) cosmological model is the existence of low-mass dark matter halos that assemble their mass sufficiently late that, despite reaching present-day virial masses comparable to those of dwarf galaxies, they never exceed the critical mass threshold required for galaxy formation \citep{Benitez-Llambay2020}. At $z = 0$, this critical threshold corresponds to a virial mass of $M_{200} \simeq 5\text{--}8\times 10^9\,M_\odot$, depending on halo concentration.\footnote{Or a maximum circular velocity of $V_{\max} \simeq 30\text{ km s}^{-1}$ for halos following the mean halo mass--concentration relation~\citep[e.g., that of][]{Ludlow2016}.} 
 
Halos well above this threshold deepen their gravitational potential wells sufficiently to accrete and cool gas from the photoheated intergalactic medium (IGM) and form stars, whereas halos well below it have their baryons photoevaporated by the cosmic ultraviolet background (UVB). Perched between these two regimes, halos sitting just below the galaxy formation threshold are predicted to retain a reservoir of warm ($T \sim 10^4\text{ K}$) gas in hydrostatic equilibrium and thermal equilibrium with the UVB, reaching central densities high enough for hydrogen to recombine and emit radiation in $21\text{ cm}$ without collapsing into stars. If these late-blooming halos also avoided star formation prior to reionization, they should remain completely dark at optical wavelengths while shining as compact neutral hydrogen (\ion{H}{I}) clouds in the radio or hydrogen recombination lines in their ionized envelopes. Such systems ---termed Reionization-Limited \ion{H}{I} Clouds (RELHICs) by~\citet{Benitez-Llambay2017}--- have long been hypothesized, first in the context of ``minihalos'', the Lyman-$\alpha$ forest, and high-velocity clouds~\citep[e.g.][]{Rees1986, Ikeuchi1986, Sternberg2002}, and subsequently established as a direct consequence of $\Lambda$CDM structure formation in cosmological hydrodynamical simulations \citep[e.g.][]{Benitez-Llambay2017, Benitez-Llambay2020, Zheng2026, Garcia-Bethencourt2026}.

The discovery of Cloud-9 with the Five-hundred-meter Aperture Spherical radio Telescope (FAST) in the vicinity of the spiral galaxy M94~\citep{Zhou2023} offered the first tantalizing observational evidence for the existence of RELHICs. Subsequent analysis~\citep[][]{Benitez-Llambay2023}, follow-up with the Karl G. Jansky Very Large Array (VLA; \citealt{Benitez-Llambay2024}) and deep optical imaging with the Hubble Space Telescope (HST; \citealt{Anand2025}) confirmed that Cloud-9 is consistent with a starless dark matter halo holding $M_{\text{HI}} \sim 10^6\,M_\odot$ of neutral hydrogen. Nevertheless, Cloud-9's projected proximity to M94 ---and the fact that the VLA imaging reveals a slightly disturbed \ion{H}{I} morphology indicative of ram-pressure interaction with M94's circumgalactic medium (CGM)~\citep{Benitez-Llambay2024}--- invites skepticism, as do other starless \ion{H}{I} clouds found near massive hosts~\citep[e.g., the recent RELHIC twin candidates around M51 reported by][]{Chen2026}. Moreover, recent FAST observations confirmed the hypothesis that Cloud-9 is actually interacting with M94's CGM. In particular, \citet{Zhou2026} demonstrated that Cloud-9 can be modelled as a two-component system, with a dynamically cold central component, and a warmer outer envelope likely expanding away from the system due to ongoing ram-pressure.

Establishing the RELHIC paradigm without any reasonable doubt therefore requires identifying a truly isolated system in the field, far from the tidal and ram-pressure influence of any massive galaxy. In this context, the recent FAST discovery of J1351+0039 (\citealt{Xu2026}; hereafter J13) offers an unprecedented opportunity to bypass these environmental ambiguities. 

As discussed in detail by~\citet{Xu2026}, J13 mirrors Cloud-9's core physical properties: (i) an extragalactic recessional velocity of $v \approx 429\text{ km s}^{-1}$ at high Galactic latitude ($b \approx 60^\circ$), ruling out Galactic high-velocity cloud contamination; (ii) a comparable \ion{H}{I} mass of $M_{\text{HI}} \approx 5 \times 10^5\,M_\odot$; (iii) a narrow line width of $\sigma_v \approx 11.6\text{ km s}^{-1}$; and (iv) small rotation ($V_{\text{rot}}/\sigma_v \ll 1$). In stark contrast to Cloud-9 and the M51 twins, however, J13 lies well outside the virial radius of any massive host. Furthermore, the Cosmicflows-4 velocity-field reconstruction~\citep{Tully2023} places the system at a reliable distance of $d \approx 3.6\text{ Mpc}$~\citep{Xu2026}, which rests on firm footing because the peculiar velocity field along this sightline is smooth and strictly monotonic. 

At this distance, J13 is remarkably isolated. While~\citet{Xu2026} ruled out any companion within $200\text{ kpc}$, cross-matching against the Updated Nearby Galaxy Catalog~\citep{Karachentsev2013} and the Local Volume Database~\citep{Pace2025} shows that its nearest known neighbors are faint dwarf galaxies roughly $0.9\text{--}1.0\text{ Mpc}$ away (PGC~1059300, LV~J1313+1003, and KKH~86, the closest in projection at $\theta = 3.7^\circ$). The nearest massive galaxy ($M_\star \ge 3 \times 10^9\,M_\odot$) is M64, located at a 3D separation of $\approx 1.9\text{ Mpc}$ ($\theta = 24.9^\circ$). Across the full $d = 3.6 \pm 0.7\text{ Mpc}$ distance uncertainty, J13 remains $\gtrsim 0.35\text{ Mpc}$ from any known galaxy and $1.9\text{--}2.2\text{ Mpc}$ from M64 ---nearly an order of magnitude beyond M64's virial radius, with a lower bound of $1.86\text{ Mpc}$ and no massive Local Volume galaxy within $\approx 20^\circ$ in projection. Coupled with the absence of an optical counterpart in the DESI Legacy Imaging Surveys ($\mu_g \gtrsim 28.1\text{ mag arcsec}^{-2}$ at $3\sigma$, corresponding to $M_\star \lesssim 10^5\,M_\odot$; \citealt{Xu2026}) and an extreme dynamical-to-baryonic mass ratio of $\sim 200$, J13 stands as the cleanest candidate to date for an isolated, starless RELHIC in the local Universe.

However, crucial questions remain about its nature. Because the large FAST beam cannot resolve the core of J13 at $3.6\text{ Mpc}$ if the system is a RELHIC, single-dish observations alone leave the small-scale gas distribution highly uncertain. Additionally, while the multi-epoch observations of J13 have likely decreased the pointing error of FAST, the precise sky localization of J13 is uncertain to within $30\text{--}60''$~\citep[see, e.g.,][]{Zhang2026}, making interferometric observations crucial to pin down its coordinates. 

In this work, we expand upon the FAST discovery of \citet{Xu2026} using VLA D-configuration $21\text{ cm}$ observations with three main goals: (i) first, to independently confirm the robustness of the J13 \ion{H}{I} detection and resolve its central gas distribution; (ii) second, to pin down its \ion{H}{I} centroid to guide future deep optical imaging tailored to either detect or rule out an optical counterpart associated with it; and (iii) to analyze its multi-scale structure for the first time in light of the quantitative predictions of the $\Lambda$CDM RELHIC model of~\citet{Benitez-Llambay2017}.

\section{Observations and Methods}
\label{Sec:Observations}

Based on data from the second data release of the FAST All Sky \ion{H}{I} Survey \citep[FASHI DR2;][]{Zhang2024,Zhang2026}, J13 was observed with FAST three times during July and August 2026 by \citet{Xu2026}, to which we refer the reader for full details on the single-dish FAST observations, data reduction, and derivation of the global properties (total flux, distance, \ion{H}{I} mass, stellar mass upper limit, and line width). For our multi-scale comparison, we adopt their reduced FAST data cube in the LSRD frame ($2\farcm9$ effective beam FWHM, $3.22\text{ km s}^{-1}$ channel width), shifted to the LSRK radio velocity frame to match our VLA-D data. At the position of J13, this implies a correction of $\Delta v_{\text{LSRK}-\text{LSRD}} = +0.48\text{ km s}^{-1}$.

Following the FAST detection, we observed J13 with the L-band receivers of the VLA in D-configuration\footnote{Project ID: VLA/26B-382; PI: A. Ben\'itez-Llambay.}, pointed at the FAST centroid $(\alpha, \delta)_{\text{J2000}} = 13^{\text{h}}51^{\text{m}}33\fs4,\, +00^\circ39'36''$. The observations were divided into two blocks of $\approx 3.5\text{ hr}$ each ($\approx 7.0\text{ hr}$ total observing time), yielding a total on-source integration time of $\approx 5.9\text{ hr}$. Each block began with a scan of 3C286 for absolute flux and bandpass calibration, while J1354-0206 was observed periodically for complex gain calibration. Data were recorded with $5\text{ s}$ correlator integration times using the WIDAR correlator with 8-bit samplers, dual polarizations, and a single $8\text{ MHz}$ spectral window bracketing the recessional velocity measured by FAST, $429.0\text{ km s}^{-1}$, in the LSRK radio velocity frame. Splitting the $8\text{ MHz}$ ($\approx 1689\text{ km s}^{-1}$) bandwidth into $1024$ channels yielded a native spectral resolution of $7.81\text{ kHz}$ ($1.65\text{ km s}^{-1}$) per channel. The first scheduling block was successfully executed on 2026 September 19. An initial attempt at the second block on 2026 September 22 suffered from poor weather and severe RFI and was therefore excluded from further analysis; the second block was subsequently re-observed successfully on 2026 October 2.

Calibration and imaging were performed using the Common Astronomy Software Applications package (\texttt{CASA} v6.6; \citealt{McMullin2007}) following standard procedures. After flagging data affected by radio frequency interference (RFI) and malfunctioning antennas, each observing block was independently calibrated for the flux density scale, bandpass, and complex gain. Then self-calibration, i.e., a couple of rounds of phase-only and one round of phase and amplitude self-calibration, was performed on the continuum image created from averaging the line-free channels, and the resulting solutions were applied to the full dataset of each block. Continuum emission was subtracted in the $uv$-plane by fitting a first-order polynomial to the line-free channels. The continuum-subtracted visibilities from both blocks were combined and imaged with \texttt{tclean} over $256 \times 256$ pixels ($38\farcm4 \times 38\farcm4$) using a $9''$ pixel size and natural weighting to increase the signal-to-noise ratio (S/N).\footnote{Using Briggs robust weighting across a range of robust parameters yields only marginal resolution gains while substantially degrading the surface-brightness sensitivity for our observations.} During the imaging process, automasking by multiple thresholds down to the $2\sigma$ level was used for the deconvolution, followed by image-plane residual continuum subtraction using a first-order polynomial across line-free channels and primary-beam correction.

The resulting natural-weighted cube has a median synthesized beam of $61\farcs2 \times 45\farcs3$ at position angle, $\text{PA} \approx -13^\circ$, with an rms noise of $\approx 1.0\text{ mJy beam}^{-1}$ per native $1.65\text{ km s}^{-1}$ channel near the pointing center. To match the spectral resolution of FAST ($3.22\text{ km s}^{-1}$) while improving per-channel S/N, we binned the cube by two velocity channels to a resolution of $3.30\text{ km s}^{-1}$ and subtracted a local per-pixel first-order spectral baseline across line-free channels bracketing the source ($200\text{--}390$ and $470\text{--}660\text{ km s}^{-1}$) to remove low-level continuum sidelobe residuals. This yields a clean central per-channel rms of $0.76\text{ mJy beam}^{-1}$ and a moment-0 column-density rms of $\sigma_{N_{\text{HI}}} = 4.06 \times 10^{18}\text{ cm}^{-2}$ over our $34\text{ km s}^{-1}$ integration window.

Imaging of each observing block revealed consistent \ion{H}{I} emission at the position and velocity of J13. Because this feature persists across both observing blocks and strengthens in the combined dataset we are confident that the detection is real. We characterize the morphology, kinematics, and properties of this emission in the following section.

\section{Results}
\label{sec:results}

\begin{figure}
    \centering
    \includegraphics[width=\columnwidth]{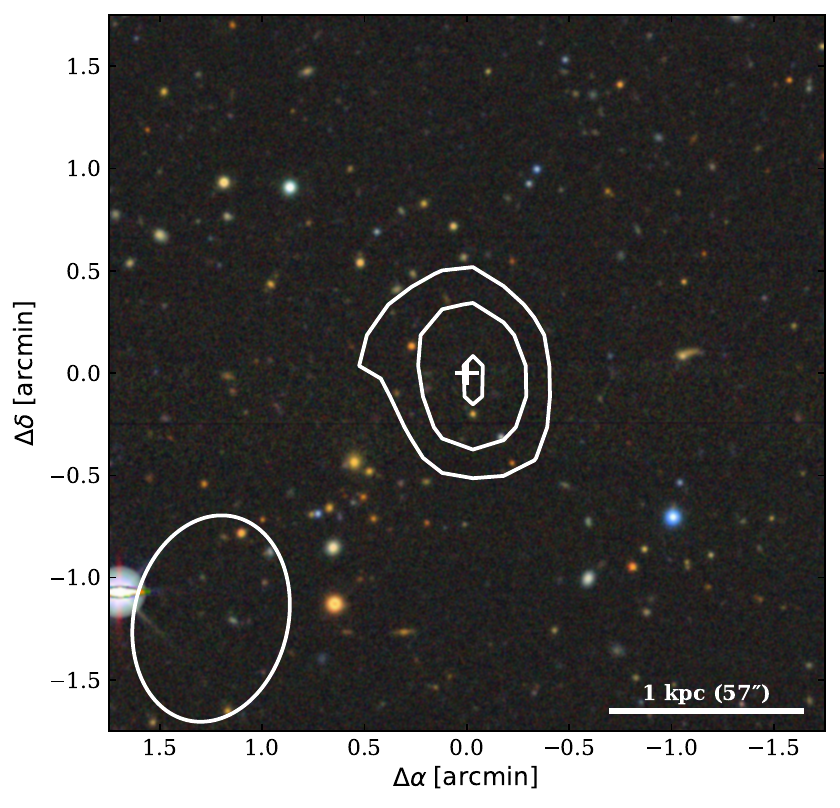}
   \caption{VLA-D integrated \ion{H}{I} column-density map (moment 0) of J13 computed over the $420\text{--}454\text{ km s}^{-1}$ velocity window, overlaid as white contours on the DESI Legacy Survey DR10 $grz$ color composite. The white contours denote the $(3.5, 4.2, 5.0)\sigma$ column-density levels ($1.42, 1.71, \text{ and } 2.03 \times 10^{19}\text{ cm}^{-2}$, relative to the moment-0 rms $\sigma_{N_{\text{HI}}} = 4.06 \times 10^{18}\text{ cm}^{-2}$), with the emission peaking at $N_{\text{HI,peak}} = 2.08 \times 10^{19}\text{ cm}^{-2}$ ($5.1\sigma$) near the \ion{H}{I} barycenter (white cross at $\alpha_{\text{J2000}} = 13^{\text{h}}51^{\text{m}}32\fs92$, $\delta_{\text{J2000}} = +00^\circ39'06\farcs9$). Coordinates are plotted relative to the \ion{H}{I} barycenter, with East to the left and North up. The VLA-D synthesized beam ($61\farcs2 \times 45\farcs3$, $\text{PA} = -13^\circ$) is shown with the white ellipse in the lower-left corner, and a $1\text{ kpc}$ physical scale bar ($57''$ at $d = 3.6\text{ Mpc}$) is shown at the lower right. No optical counterpart is associated with the \ion{H}{I} core.}
    \label{fig:moment0}
\end{figure}

To extract the total \ion{H}{I} column-density (moment 0; Fig.~\ref{fig:moment0}) and kinematic (moment 1;  Fig.~\ref{fig:moment1}) maps of J13 from the VLA-D data cube, we define a velocity integration range by optimizing the S/N, which yields an integration window of $420\text{--}454\text{ km s}^{-1}$. This range roughly matches the core extent of the FAST line profile~\citep{Xu2026}, though it omits a low-surface-brightness blueshifted wing present in FAST across $405 \lesssim v / \mathrm{km\,s^{-1}} \lesssim 420$, which lies near the per-channel noise in VLA-D.\footnote{To prevent artificial broadening from summing discrete velocity channels, the moment maps were computed using fractional-channel weights at the velocity boundaries.} Table~\ref{tab:obs_props} summarizes the global FAST and core VLA-D \ion{H}{I} properties derived in this section.

We define the source spatial mask by isolating contiguous emission above the $3.5\sigma$ threshold ($N_{\text{HI}} \ge 3.5\sigma = 1.42 \times 10^{19}\text{ cm}^{-2}$) in the column-density map. Within this mask, we derive the systemic velocity as the intensity-weighted first moment of the spatially integrated spectrum over the adopted $420\text{--}454\text{ km s}^{-1}$ velocity range.\footnote{Computing $v_{\text{sys}}$ from the integrated spectrum rather than averaging the 2D velocity field avoids bias from low-S/N pixels near the mask boundaries, though we have checked that both methods agree to within $\approx 0.3\text{--}0.4\text{ km s}^{-1}$.} This yields a systemic velocity of $v_{\text{sys,LSRK}} = 435.4 \pm 1.1\text{ km s}^{-1}$ (where the uncertainty is estimated via Monte Carlo realizations of the channel noise). In comparison, integrating the FAST spectrum~\citep{Xu2026} over its full $405\text{--}450\text{ km s}^{-1}$ window yields a flux-weighted centroid of $v_{\text{sys,LSRK}} = 427.2 \pm 0.8\text{ km s}^{-1}$ (restricting the integration to the narrower $416.5\text{--}443.5\text{ km s}^{-1}$ core window corresponding to \citealt{Xu2026} recovers $429.7\text{ km s}^{-1}$, consistent with their $429.0 \pm 1.4\text{ km s}^{-1}$ in LSRD). Although the global FAST centroid lies $\approx 8.2\text{ km s}^{-1}$ below the VLA-D value, the emission peaks of both datasets match; the global FAST spectrum peaks at $433.8\text{ km s}^{-1}$ (and at $437.0\text{ km s}^{-1}$ at the VLA-D core position), matching the VLA-D core ($435.4 \pm 1.1\text{ km s}^{-1}$), and both profiles share the same cutoff near $445\text{--}450\text{ km s}^{-1}$. The lower global FAST centroid is driven by an extended, low-surface-brightness blueshifted component across $405\text{--}420\text{ km s}^{-1}$ that lies below the VLA-D per-channel detection limit. Indeed, evaluating FAST over the identical VLA-D window ($420\text{--}454\text{ km s}^{-1}$) yields $432.4\text{ km s}^{-1}$, reducing the offset to $\Delta v = 3.0\text{ km s}^{-1}$ (less than a single channel).

Over the $420\text{--}454\,\mathrm{km\,s^{-1}}$ velocity window, integrating the VLA-D surface brightness within the $3.5\sigma$ spatial mask ($\Omega_{\text{mask}} = 0.83\,\Omega_{\text{VLA}}$, where $\Omega_{\text{VLA}} = 0.87\text{ arcmin}^2$ is the synthesized beam solid angle) via $S_\nu = \sum I_{\nu,i}\,\Delta\Omega_{\text{pix}}/\Omega_{\text{VLA}}$ yields an enclosed core flux of $S_{\rm int,VLA} = 0.035 \pm 0.006\,\mathrm{Jy\,km\,s^{-1}}$ (integrated $\mathrm{S/N} = 6.2\sigma$), corresponding to an enclosed \ion{H}{I} mass of $M_{\rm HI,VLA} = (1.07 \pm 0.18) \times 10^5\,M_\odot$ at $d = 3.6\,\mathrm{Mpc}$. Because the $3.5\sigma$ contour clips the outer wings of the synthesized beam and the fainter surrounding envelope, this mask-integrated value strictly measures the high-column-density core above $1.42 \times 10^{19}\text{ cm}^{-2}$; for reference, the single peak-pixel spectrum yields $S_{\rm int,peak} = 0.052 \pm 0.009\,\mathrm{Jy\,km\,s^{-1}}$ ($M_{\rm HI,peak} = (1.59 \pm 0.26) \times 10^5\,M_\odot$). In comparison, re-extracting the total flux from the reduced FAST cube of \citet{Xu2026} across its full $405\text{--}450\,\mathrm{km\,s^{-1}}$ line profile yields $S_{\rm int,FAST} = 0.160 \pm 0.015\,\mathrm{Jy\,km\,s^{-1}}$ ($M_{\rm HI,FAST} = (4.89 \pm 0.45) \times 10^5\,M_\odot$, consistent within $1\sigma$ with the value reported by~\citealt{Xu2026}). The dense $3.5\sigma$ core detected by the VLA-D therefore accounts for $\approx 22\%$ of the total neutral gas ($\approx 33\%$ from the peak-pixel estimator), with the remaining $\approx 67\text{--}78\%$ ($\Delta M_{\text{HI}} \approx (3.3\text{--}3.8) \times 10^5\,M_\odot$) residing outside the $3.5\sigma$ contour in a lower-surface-brightness envelope.

\begin{table}
\caption{Observed \ion{H}{I} properties of J1351+0039 ($d = 3.6\text{ Mpc}$).}
\label{tab:obs_props}
\centering
\begin{tabular}{lcc}
\hline\hline
Property & FAST (Global) & VLA-D (Core) \\
\hline
Beam FWHM & $2\farcm9 \times 2\farcm9$ & $61\farcs2 \times 45\farcs3$ \\
Channel width $\Delta v$ ($\mathrm{km\,s^{-1}}$) & $3.22$ & $3.30$ \\
Integration window ($\mathrm{km\,s^{-1}}$) & $405\text{--}450$ & $420\text{--}454$ \\
$\alpha_{\mathrm{J2000}}$ & $13^{\mathrm{h}}51^{\mathrm{m}}33\fs4$ & $13^{\mathrm{h}}51^{\mathrm{m}}32\fs92$ \\
$\delta_{\mathrm{J2000}}$ & $+00^\circ39'36''$ & $+00^\circ39'06\farcs9$ \\
$v_{\mathrm{sys,LSRK}}$ (Mom.~1; $\mathrm{km\,s^{-1}}$) & $427.2 \pm 0.8$ & $435.4 \pm 1.1$ \\
$v_{0,\mathrm{LSRK}}$ (Gaussian; $\mathrm{km\,s^{-1}}$) & $427.3 \pm 1.2$ & $435.5 \pm 2.2$ \\
$\sigma_v$ (Gaussian; $\mathrm{km\,s^{-1}}$)\tablefootmark{a} & $13.0 \pm 1.2$ & $12.4 \pm 2.2$ \\
$W_{50}$ (Gaussian; $\mathrm{km\,s^{-1}}$)\tablefootmark{a} & $30.7 \pm 2.7$ & $29.2 \pm 5.2$ \\
$N_{\mathrm{HI,0}}$ ($10^{18}\,\mathrm{cm^{-2}}$)\tablefootmark{b} & $3.52 \pm 0.43$ & $17.20 \pm 3.51$ \\
$S_{\mathrm{int}}$ ($\mathrm{Jy\,km\,s^{-1}}$)\tablefootmark{c} & $0.160 \pm 0.015$ & $0.035 \pm 0.006$ \\
$M_{\mathrm{HI}}$ ($10^5\,M_\odot$)\tablefootmark{c} & $4.89 \pm 0.45$ & $1.07 \pm 0.18$ \\
\hline
\end{tabular}
\tablefoot{
\tablefoottext{a}{Observed Gaussian widths (instrumental channel broadening $\sigma_{\mathrm{inst}} = \Delta v / 2.355 \approx 1.4\,\mathrm{km\,s^{-1}}$ changes $\sigma_v$ by $< 0.1\,\mathrm{km\,s^{-1}}$ in quadrature).}
\tablefoottext{b}{Azimuthally averaged central column density in the innermost radial annulus ($R \le 1.05\text{ kpc}$ for FAST; $R \le 0.46\text{ kpc}$ for VLA-D; peak VLA-D pixel $N_{\mathrm{HI,peak}} = 2.08 \times 10^{19}\,\mathrm{cm^{-2}}$, $5.1\sigma$).}
\tablefoottext{c}{VLA-D flux and mass integrated inside the $3.5\sigma$ spatial mask ($\Omega_{\mathrm{mask}} = 0.83\,\Omega_{\mathrm{VLA}}$); peak-pixel lower limit is $S_{\mathrm{int,peak}} = 0.052 \pm 0.009\,\mathrm{Jy\,km\,s^{-1}}$ ($M_{\mathrm{HI,peak}} = (1.59 \pm 0.26) \times 10^5\,M_\odot$).}
}
\end{table}

\subsection{The \ion{H}{I} column density map} 

Fig.~\ref{fig:moment0} shows the resulting \ion{H}{I} column-density isocontours overlaid on the DESI Legacy Survey DR10 $grz$ optical image, with the white contours corresponding to $(3.5, 4.2, 5.0)\sigma$ relative to the moment-0 rms $\sigma_{N_{\text{HI}}} = 4.06 \times 10^{18}\text{ cm}^{-2}$. The 2D column-density map reaches a clear peak of $N_{\text{HI,peak}} = 2.08 \times 10^{19}\text{ cm}^{-2}$ ($\text{S/N}_{\text{peak}} = 5.1\sigma$). For a 2D Gaussian synthesized beam, the area enclosed above a fraction $f$ of the peak is $\Omega(f) = -\ln(f)\,\Omega_{\text{VLA}}$; at our $3.5\sigma$ contour ($f \approx 0.68$), an unresolved point source would enclose only $0.38\,\Omega_{\text{VLA}}$, whereas the observed $3.5\sigma$ region encloses $0.83\,\Omega_{\text{VLA}}$ ($32$ pixels). This indicates that the central core is marginally resolved on the scale of the VLA-D beam ($\approx 0.92\text{ kpc}$ FWHM at $\approx 3.6$ Mpc), with the peak column density still representing a beam-averaged lower limit on the intrinsic central column density.

Remarkably, the VLA-D \ion{H}{I} barycenter ($\alpha_{\text{J2000}} = 13^{\text{h}}51^{\text{m}}32\fs92$, $\delta_{\text{J2000}} = +00^\circ39'06\farcs9$) coincides closely with the multi-epoch FAST centroid (offset by $\approx 30''$, well within FAST's pointing uncertainty). The agreement between the VLA-D and FAST centroids, together with the matching recessional velocity, unambiguously confirms the source at this location and reinforces the absence of an optical counterpart in DESI LS DR10.

\subsection{The \ion{H}{I} velocity structure}
\label{subsec:velocity}

\begin{figure}
    \centering
    \includegraphics[width=\columnwidth]{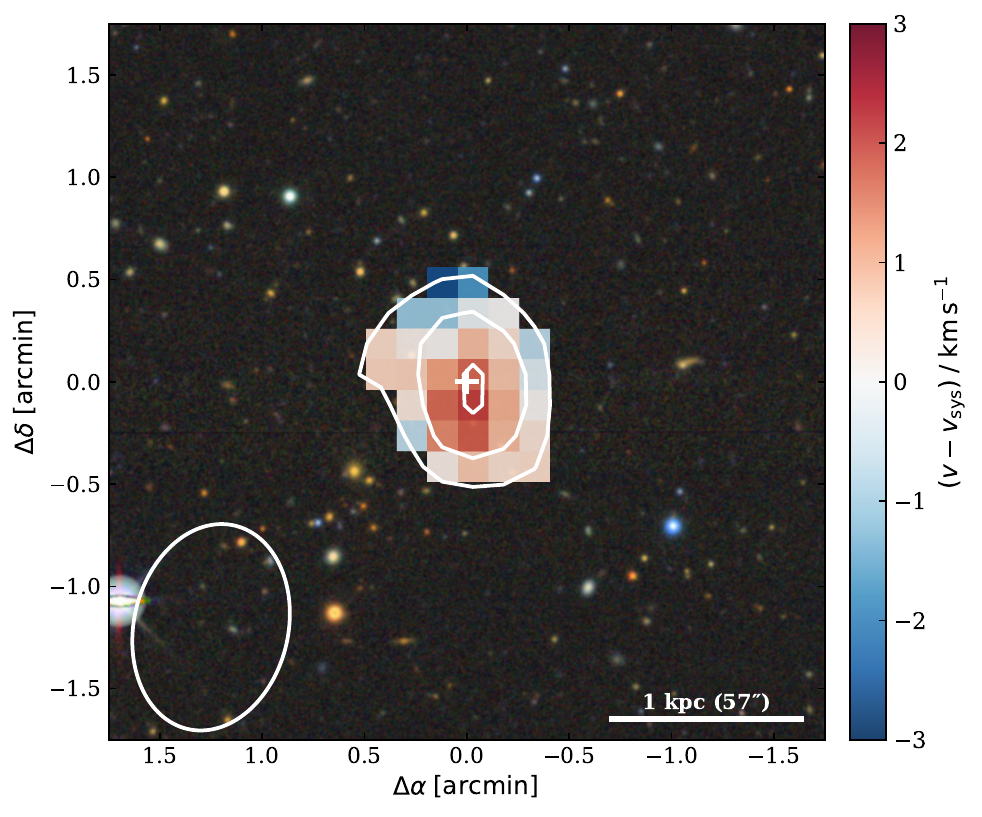}
    \caption{Intensity-weighted velocity field of J13 relative to the systemic velocity, $\Delta v = v - v_{\rm sys}$ (where $v_{\rm sys,LSRK} = 435.4\,\mathrm{km\,s^{-1}}$), overlaid on the DESI Legacy Survey DR10 $grz$ color image. The velocity map is masked to regions with $N_{\rm HI} \geq 3.5\sigma = 1.42 \times 10^{19}\,\mathrm{cm^{-2}}$, with white contours denoting $(3.5, 4.2, 5.0)\sigma$ column densities as in Fig.~\ref{fig:moment0}. Coordinates are relative to the \ion{H}{I} barycenter ($\alpha_{\rm J2000} = 13^{\rm h}51^{\rm m}32\fs92$, $\delta_{\rm J2000} = +00^\circ39'06\farcs9$), with East to the left and North up. The synthesized beam ($61\farcs2 \times 45\farcs3$, $\mathrm{PA} = -13^\circ$) is shown at the lower left, and a $1\,\mathrm{kpc}$ linear scale bar ($57''$ at $d = 3.6\,\mathrm{Mpc}$) is shown at the lower right. The weak apparent velocity gradient ($\Delta v \sim \pm 2.5\,\mathrm{km\,s^{-1}}$) runs from redshifted gas in the South to blueshifted gas in the North and likely originates from beam-correlated noise.}
    \label{fig:moment1}
\end{figure}

Fig.~\ref{fig:moment1} displays the intensity-weighted mean velocity field (moment 1), computed across the $420\text{--}454\text{ km s}^{-1}$ velocity window and masked to the $N_{\text{HI}} \ge 3.5\sigma$ region. The core exhibits a weak apparent velocity gradient spanning $\Delta v \approx \pm 2.5\text{ km s}^{-1}$ around $v_{\text{sys,LSRK}} = 435.4\text{ km s}^{-1}$, with redshifted velocities toward the center and South, and blueshifted velocities toward the North. While beam smearing across the marginally resolved core would dilute any intrinsic rotation, two lines of evidence show that the weak apparent variation in Fig.~\ref{fig:moment1} is consistent with zero ordered rotation. 

\begin{figure*}
    \centering
    \includegraphics[width=\linewidth]{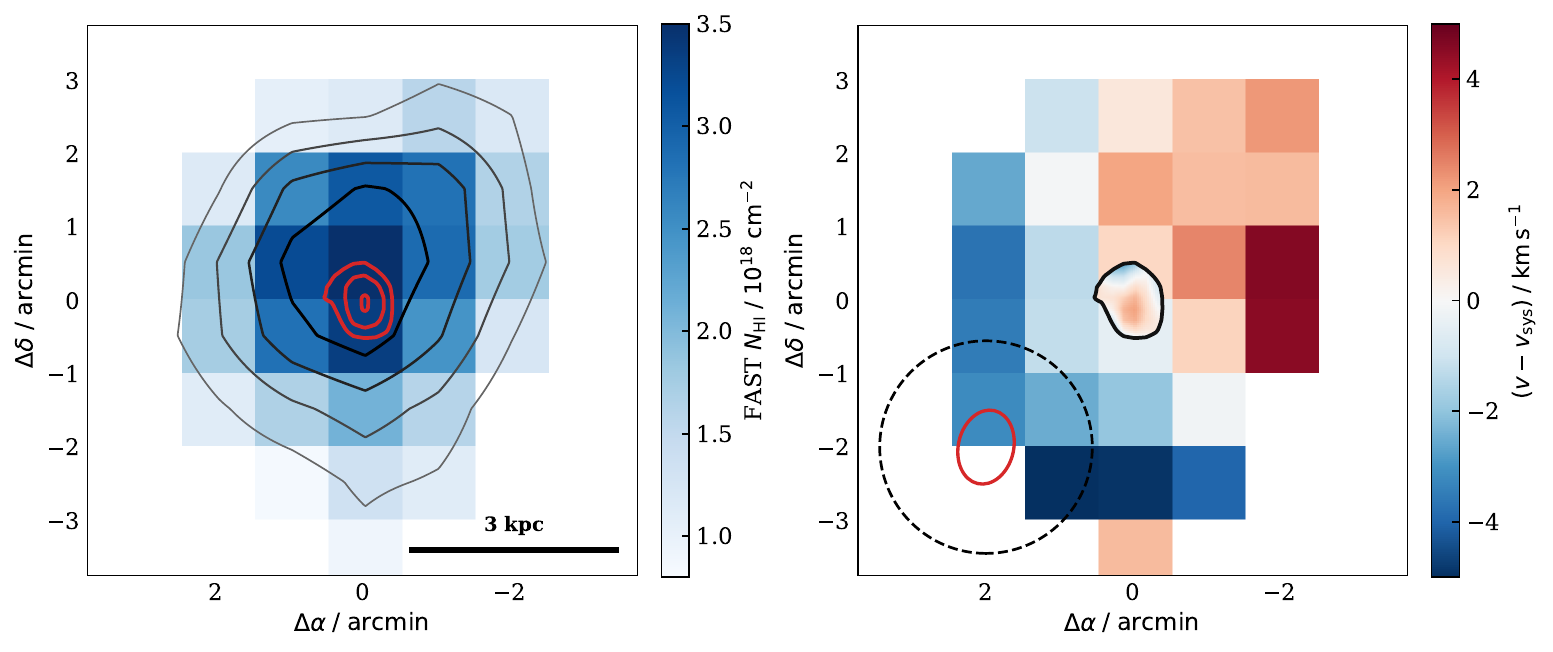}
    \caption{Multi-scale spatial and kinematic comparison of J13 between the FAST observation (probing the extended diffuse envelope) and the VLA D-array observation (probing the compact, high-density core). Coordinates are offset relative to the \ion{H}{I} barycenter ($\alpha_{\rm J2000} = 13^{\rm h}51^{\rm m}32\fs92$, $\delta_{\rm J2000} = +00^\circ39'06\farcs9$). In the {\it left panel}, the background discrete pixels and grey contours trace the FAST neutral hydrogen column density ($N_{\rm HI} \in [0.8, 3.5] \times 10^{18}\,\mathrm{cm^{-2}}$, with contours at $1.2, 1.8, 2.4, 3.0 \times 10^{18}\,\mathrm{cm^{-2}}$). The red solid contours denote the VLA-D high-resolution column density at $(3.5, 4.2, 5.0)\sigma$ (outer contour $1.42 \times 10^{19}\,\mathrm{cm^{-2}}$). The {\it right panel} shows the intensity-weighted line-of-sight velocity field of each dataset relative to its respective systemic velocity ($v_{\rm sys,FAST} = 427.8\,\mathrm{km\,s^{-1}}$ for the native $1'$ FAST map; $v_{\rm sys,VLA} = 435.4\,\mathrm{km\,s^{-1}}$ for the overlaid VLA-D core within its $3.5\sigma$ mask, outlined in black). The black dashed circle and red ellipse in the lower-left corner of the right panel indicate the FAST ($2\farcm9$) and VLA-D ($61\farcs2 \times 45\farcs3$) beam FWHMs, respectively.}
    \label{fig:multiscale}
\end{figure*}

First, in  Fig.~\ref{fig:multiscale}, the moment-0 (left) and moment-1 (right) maps for FAST and VLA-D indicate that across the full FAST footprint, a mild velocity gradient ($V_{\text{rot}} \approx 4.2\text{ km s}^{-1}$; see also \citealt{Xu2026}) runs from blueshifted gas in the East/South-East to redshifted gas in the West/North-West; no coherent gradient aligned with this axis is present in the VLA-D core. Second, a Monte Carlo null test ---in which we inject real line-free VLA-D noise blocks onto a non-rotating Gaussian core fitted directly to the observed moment-0 map with a uniform velocity dispersion, $\sigma_v = 12.4\text{ km s}^{-1}$, and process them through the same $420\text{--}454\text{ km s}^{-1}$ window and $3.5\sigma$ mask--- produces an apparent moment-1 velocity span at least as large as the observed value in $43\%$ of realizations (and a linear gradient $\ge 1.1\text{ km s}^{-1}$ in $69\%$). Thus, the apparent VLA-D velocity structure most likely arises from beam-correlated noise.

However, in the unlikely event that the $\sim 2\text{ km s}^{-1}$ velocity gradient reflects genuine coherent gas motion within the core, its magnitude is dynamically negligible compared to the observed 1D velocity dispersion of the gas. A single-component Gaussian fit to the VLA-D \ion{H}{I} line profile (Fig.~\ref{fig:spectrum}) yields $\sigma_{\text{VLA-D}} = 12.4 \pm 2.2\text{ km s}^{-1}$, implying a rotation-to-dispersion ratio in the core of $V_{\text{rot}}/\sigma_v \lesssim 0.2 \ll 1$. This places the core of J13 in a dispersion-supported regime, strongly disfavouring a thin, rotationally supported disk interpretation. Furthermore, because a dark-matter-free, self-gravitating gas cloud of mass $M_{\text{gas,core}} = 1.36\,M_{\text{HI,VLA}} \approx 1.5 \times 10^5\,M_\odot$ (accounting for helium) and radius $R_{\text{core}} \lesssim 0.46\text{ kpc}$ has an escape velocity of only $v_{\text{esc}} \approx 1.7\text{ km s}^{-1} \ll \sigma_v$, an unbound core would disperse on a crossing timescale of $t_{\text{cross}} \sim R_{\text{core}}/\sigma_v \sim 35\text{ Myr}$. Neglecting external pressure from the surrounding gas envelope, confining a gas sphere with the FAST velocity dispersion ($\sigma_v \approx 13.0\text{ km s}^{-1}$) via gravity alone yields an order-of-magnitude dynamical mass of $M_{\text{dyn}}(\lesssim 0.46\text{ kpc}) \approx 3\sigma_v^2 R_{\text{core}}/G \sim 5.4 \times 10^7\,M_\odot$ ($M_{\text{dyn}}/M_{\text{gas,core}} \sim 360$). Even accounting for partial pressure confinement by the extended outer envelope (which we model self-consistently in Sec.~\ref{sec:relhic_modeling}), the core cannot be self-gravitating and must reside within a deep dark matter potential well, in agreement with the interpretation of~\citet{Xu2026} using FAST.

\subsection{J13's spectrum and \ion{H}{I} mass}

\begin{figure}[]
    \centering
    \includegraphics[width=\columnwidth]{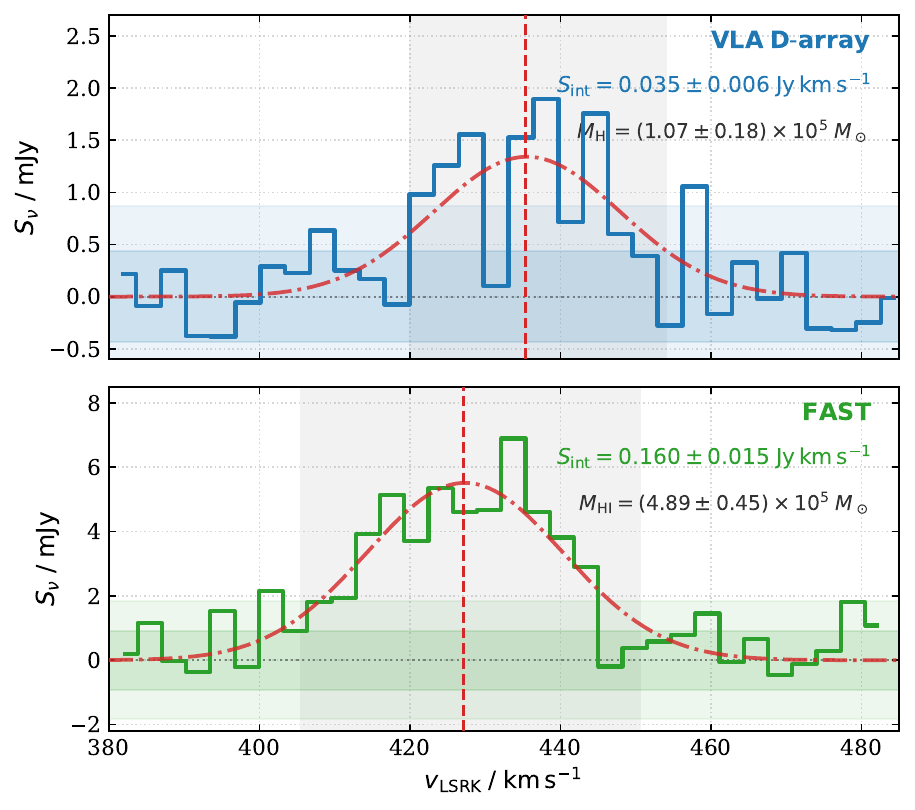}
    \caption{Global \ion{H}{I} line profiles of J13 at matched spectral resolution ($3.30$ vs.\ $3.22\,\mathrm{km\,s^{-1}}$). The top panel shows the VLA-D spectrum integrated inside the $3.5\sigma$ column-density mask, and the bottom panel shows the global FAST spectrum. Shaded grey vertical bands indicate the respective velocity integration windows ($420\text{--}454\text{ km s}^{-1}$ for VLA-D; $405\text{--}450\text{ km s}^{-1}$ for FAST). Vertical red dashed lines mark the intensity-weighted systemic velocities ($v_{\mathrm{sys,LSRK}} = 435.4\,\mathrm{km\,s^{-1}}$ for VLA-D; $427.2\,\mathrm{km\,s^{-1}}$ for FAST). Darker and lighter horizontal bands represent the $\pm 1\sigma_{\mathrm{rms}}$ and $\pm 2\sigma_{\mathrm{rms}}$ noise levels ($\sigma_{\mathrm{rms}} = 0.43\,\mathrm{mJy}$ for VLA-D; $\sigma_{\mathrm{rms}} = 0.92\,\mathrm{mJy}$ for FAST). Within the $3.5\sigma$ mask, the VLA-D recovers $S_{\mathrm{int, VLA}} = 0.035 \pm 0.006\,\mathrm{Jy\,km\,s^{-1}}$ ($M_{\mathrm{HI}} = (1.07 \pm 0.18) \times 10^5\,M_\odot$ at $d = 3.6\,\mathrm{Mpc}$), while FAST measures $S_{\mathrm{int, FAST}} = 0.160 \pm 0.015\,\mathrm{Jy\,km\,s^{-1}}$ ($M_{\mathrm{HI}} = (4.89 \pm 0.45) \times 10^5\,M_\odot$). Red dash-dotted curves show single-component Gaussian fits across $380\text{--}485\,\mathrm{km\,s^{-1}}$, yielding $\sigma_{\mathrm{VLA-D}} = 12.4 \pm 2.2\,\mathrm{km\,s^{-1}}$ ($W_{50,\mathrm{VLA-D}} = 29.2 \pm 5.2\,\mathrm{km\,s^{-1}}$) and $\sigma_{\mathrm{FAST}} = 13.0 \pm 1.2\,\mathrm{km\,s^{-1}}$ ($W_{50,\mathrm{FAST}} = 30.7 \pm 2.7\,\mathrm{km\,s^{-1}}$).}
    \label{fig:spectrum}
\end{figure}

Fig.~\ref{fig:spectrum} displays the global (spatially integrated over the $3.5\sigma$ mask) VLA-D spectrum of J13 (top panel) alongside the global FAST spectrum (bottom panel), both at comparable spectral resolution ($3.30$ vs.\ $3.22\text{ km s}^{-1}$). Each spectrum is integrated over its tailored velocity window (shaded grey bands: $420\text{--}454\text{ km s}^{-1}$ for VLA-D and $405\text{--}450\text{ km s}^{-1}$ for FAST). Relative to the baseline rms uncertainty of $\sigma_{\text{rms}} = 0.43\text{ mJy}$ in the 1D VLA-D spectrum, the line profile spans $\approx 34\text{ km s}^{-1}$ with an integrated statistical significance of $6.2\sigma$.\footnote{The total uncertainty on $S_{\text{int,VLA}} = 0.035 \pm 0.006\text{ Jy km s}^{-1}$ combines the empirical correlated-channel statistical uncertainty ($\sigma_{\text{stat}} = 0.0057\text{ Jy km s}^{-1}$) measured from line-free channels and a conservative $5\%$ flux-scale calibration uncertainty in quadrature.} Fitting a single-component Gaussian across the full displayed velocity range ($380\text{--}485\text{ km s}^{-1}$, weighted by the per-channel rms; red dash-dotted lines in Fig.~\ref{fig:spectrum}) yields $v_{0,\text{VLA-D}} = 435.5 \pm 2.2\text{ km s}^{-1}$ ($\sigma_{\text{VLA-D}} = 12.4 \pm 2.2\text{ km s}^{-1}$, $W_{50,\text{VLA-D}} = 29.2 \pm 5.2\text{ km s}^{-1}$) and $v_{0,\text{FAST}} = 427.3 \pm 1.2\text{ km s}^{-1}$ ($\sigma_{\text{FAST}} = 13.0 \pm 1.2\text{ km s}^{-1}$, $W_{50,\text{FAST}} = 30.7 \pm 2.7\text{ km s}^{-1}$) for VLA-D and FAST, respectively. Both centroid velocities agree within their uncertainties with the corresponding moment-1 systemic velocities, and the VLA-D and FAST line widths are in close agreement ($\sigma_{\text{VLA-D}} \approx \sigma_{\text{FAST}} \approx 12\text{--}13\text{ km s}^{-1}$). Moreover, neither spectrum exhibits the double-peaked profile characteristic of coherent rotation in inclined disk galaxies, reinforcing our conclusion that the system is dispersion-dominated ($V_{\text{rot}}/\sigma_v \ll 1$).

While one might be tempted to ascribe the $\approx 78\%$ of the FAST flux outside the $3.5\sigma$ VLA-D contour ($\Delta M_{\text{HI}} \approx 3.8 \times 10^5\,M_\odot$) to the limited VLA-D visibilities sampling the source, at $\approx 1.4\text{ GHz}$ the minimum VLA-D baseline ($b_{\text{min}} \approx 35\text{ m}$) corresponds to an effective largest angular scale of $\theta_{\text{LAS}} \approx 15'$. Because FAST observations demonstrate that the system is at least a factor of two more compact than $\theta_{\text{LAS}}$, interferometric spatial filtering is unlikely to be the dominant reason for the missing flux. Instead, the lower-column-density outer gas lies below the surface-brightness detection threshold of the VLA-D data relative to FAST.

Any compact gas structures smaller than the FAST beam suffer strong beam dilution in FAST and would appear at higher beam-averaged surface brightness in VLA-D; conversely, smooth extended emission maintains a lower surface brightness across many independent VLA-D beams. Outside the central core, the absence of any contiguous $\ge 3.5\sigma$ detections across the FAST footprint places an upper limit of $\langle N_{\text{HI}} \rangle < 1.42 \times 10^{19}\text{ cm}^{-2}$ on every independent VLA-D resolution element ($\sim 53''$, $\approx 0.92\text{ kpc}$), ruling out scenarios in which the remaining gas resides in bright, compact clumps or high-column-density tidal tails. Rather, the emission outside the $3.5\sigma$ core is naturally explained by a smooth, radially declining envelope extending to a radius of $R \lesssim 2\text{ kpc}$ (as confirmed by our forward-modeling in Sec.~\ref{sec:relhic_modeling}), which is smoothed by the FAST beam into the observed $R \sim 3\text{--}5\text{ kpc}$ FAST footprint.

\section{Is J13 consistent with a RELHIC?}
\label{sec:relhic_modeling}

To test whether the \ion{H}{I} structure of J13 is physically consistent with a RELHIC, we perform a Bayesian inference analysis using the framework introduced in~\citet{Turini2026}, adopting a $\Lambda$CDM cosmology with $h = 0.6777$, $\Omega_m = 0.307$, $\Omega_\Lambda = 0.693$, and $\Omega_b = 0.04825$. 

For a given Navarro--Frenk--White (NFW; \citealt{Navarro1996}) dark matter halo parameterized by its virial mass, $M_{200}$, and concentration, $c_{200}$, the spherical hydrostatic equilibrium equation\footnote{The large velocity dispersion ($\sigma_v \approx 12\text{--}13\text{ km s}^{-1}$), and round morphology imply that J13 must be predominantly pressure-supported regardless of inclination ($V_{\text{rot}}/\sigma_v \ll 1$); we therefore neglect rotation in the modeling.}, together with a suitable equation of state adopting the $z = 0$ \citet{Haardt2001} cosmic ultraviolet background (UVB)\footnote{We adopted the \citet{Haardt2001} UVB for consistency with previous work~\citep{Benitez-Llambay2017}, and the simulations of~\citet{Turini2026}. For RELHICs, the equation of state is determined by a balance between cooling and photoheating at high densities, and by the photoheating timescale at low densities.} and the \citet{Rahmati2013} self-shielding prescription, uniquely determines the radial gas density profile, temperature structure, and neutral hydrogen fraction, yielding an intrinsic projected column density profile $N_{\text{HI,intr}}(R)$ with no free parameters once the boundary condition at infinity is fixed to the cosmic mean~\citep{Benitez-Llambay2017}. This model allows us to infer RELHIC host dark matter halo properties in simulations accurately~\citep{Turini2026}.

To compare these theoretical profiles directly against the FAST and VLA-D observations without introducing deconvolution artifacts, we forward-model the instrumental response by placing the models at $d = 3.6\text{ Mpc}$ and convolving $N_{\text{HI,intr}}(R)$ with the respective telescope beams. In particular, we adopt a circularized $52\farcs65$ FWHM Gaussian beam for VLA-D\footnote{The size of the synthesized VLA-D beam is $61\farcs2 \times 45\farcs3$, with position angle $\text{PA} \approx -13^\circ$. Our circularized beam conserves the total area. For an axis ratio of $\approx 1.35$, the difference between azimuthally averaging a 2D elliptical Gaussian convolution and a 1D circularized convolution is $\lesssim 2\%$, well below our observational uncertainties.} and a $2\farcm9$ FWHM Gaussian beam for FAST. The azimuthally averaged radial column-density profiles are extracted from the unmasked moment-0 maps in concentric annuli centered on the VLA-D barycenter: $N_{\text{FAST}} = 5$ annuli of width $1\farcm0 \approx 1.05\text{ kpc}$ and $N_{\text{VLA}} = 2$ annuli of width $26\farcs3 \approx 0.46\text{ kpc}$ ($R \le 0.92\text{ kpc}$, restricting VLA-D to the central synthesized-beam main lobe).

Because adjacent annuli share beam-correlated noise, for each dataset $k$ we adopt a full-covariance Gaussian log-likelihood over the $N_k$ radial annuli,\footnote{We verified that adopting a diagonal likelihood, rebinning to independent beam-spaced annuli, integrating VLA-D over the matched FAST velocity window ($405\text{--}450\text{ km s}^{-1}$), or varying the distance across the full \citet{Xu2026} uncertainty ($3.6 \pm 0.7\text{ Mpc}$, i.e., $\pm 19\%$) leaves the inferred halo mass and concentration consistent within their $1\sigma$ uncertainties.}
\begin{equation}
\ln\mathcal{L}_k = -\frac{1}{2}\left[\Delta\mathbf{N}_k^{\mathsf{T}}\,\mathbf{C}_{\text{eff},k}^{-1}\,\Delta\mathbf{N}_k + \ln\det\left(2\pi\,\mathbf{C}_{\text{eff},k}\right)\right],
\end{equation}
where $\Delta\mathbf{N}_k = \mathbf{N}_{\text{HI,obs},k} - \mathbf{N}_{\text{HI,conv},k}$, $\mathbf{C}_{\text{eff},k} = \mathbf{C}_{\text{obs},k} + \mathrm{diag}\!\left((f\,N_{\text{HI,conv},i})^2\right)$, $\mathbf{C}_{\text{obs},k}$ is the empirical radial-bin covariance matrix (measured directly from line-free windows of the cube for VLA-D, and constructed for FAST by scaling the empirical line-free radial correlation matrix by the beam-averaged annular uncertainties, $\sigma_{\text{bg,FAST}}/\sqrt{\textrm{max}(1,N_{\text{beams}})}$), and $f$ is a relative nuisance parameter accounting for residual modeling uncertainties or azimuthal scatter. We sample $(\log_{10}(M_{200}/M_\odot),\, c_{200},\, \ln f)$ using {\tt dynesty}~\citep{Speagle2020} with uniform priors over $\log_{10}(M_{200}/M_\odot) \in [9.4, 10.6]$, $c_{200} \in [1.5, 25.0]$, and $\ln f \in [-8.0, 0.5]$, performing three independent inferences: (i) FAST alone, (ii) VLA-D alone, and (iii) both datasets jointly ($\ln\mathcal{L}_{\text{joint}} = \ln\mathcal{L}_{\text{FAST}} + \ln\mathcal{L}_{\text{VLA-D}}$).

\begin{figure*}
    \centering
    \includegraphics[width=\textwidth]{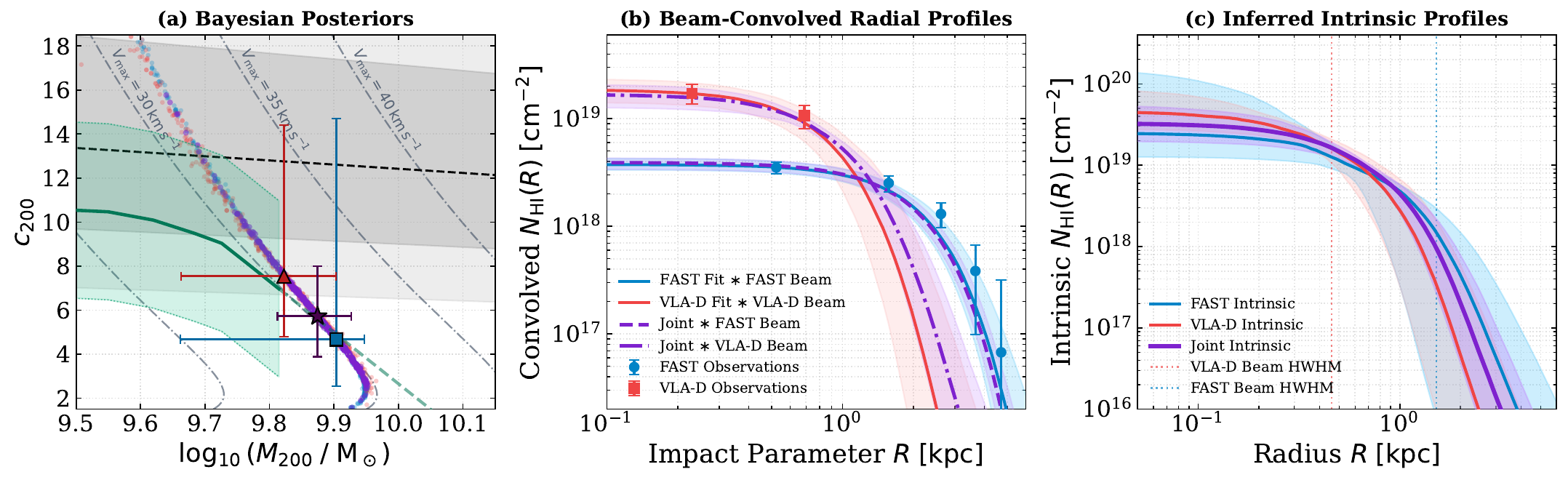}
    \caption{Bayesian RELHIC modeling of the multi-scale \ion{H}{I} column-density profile of J13 at $d = 3.6\text{ Mpc}$. \textit{Panel~(a):} Marginalized posterior distributions in the $(\log_{10}[M_{200}/M_\odot],\, c_{200})$ plane under our fiducial uniform priors, comparing the FAST-only fit (blue points; median square at $[9.90, 4.7]$), the VLA-D-only fit (red points; median triangle at $[9.82, 7.5]$), and the joint FAST + VLA-D fit (purple points; median star at $[9.87, 5.7]$), with error bars indicating $16\text{--}84\%$ percentiles. The dashed black curve and dark/light gray shaded bands show the median, $1\sigma$, and $2\sigma$ $\Lambda$CDM mass--concentration relation of \citet{Ludlow2016}. The solid dark-green curve and green shaded band show the simulated RELHIC mass--concentration relation of \citet{Turini2026}, with the dashed green line extrapolating the trend above $\log_{10}(M_{200}/M_\odot) \approx 9.8$. Gray dash-dotted curves trace loci of constant halo maximum circular velocity ($V_{\max} = 25, 30, 35, \text{ and } 40\text{ km s}^{-1}$ from left to right). \textit{Panel~(b):} Comparison between the observed azimuthally averaged radial \ion{H}{I} column-density profiles ---FAST (blue circles) and VLA-D core (red squares)--- and the forward-modeled, beam-convolved RELHIC predictions. Solid blue and red curves (with $16\text{--}84\%$ percentiles) show the FAST and VLA-D fits, respectively, while the purple dashed (FAST beam) and purple dash-dotted (VLA-D beam) curves show the simultaneous joint model. \textit{Panel~(c):} Reconstructed intrinsic \ion{H}{I} column-density profiles and $16\text{--}84\%$ percentiles inferred from FAST alone (blue), VLA-D alone (red), and the joint observations (purple). Vertical dotted lines mark the HWHM resolution scales of the VLA-D (red) and FAST (blue) beams.}
    \label{fig:relhic_bayesian}
\end{figure*}

Fig.~\ref{fig:relhic_bayesian} and Table~\ref{tab:relhic_fits} summarize the resulting Bayesian constraints. As shown in Panel~(a), each single-instrument dataset exhibits the expected mass--concentration degeneracy inherent to RELHIC profiles~\citep[see, e.g.,][]{Turini2026}. This degeneracy stems from the fact that a lower halo mass can be compensated by a higher central concentration to deepen the gravitational potential well and maintain a high \ion{H}{I} mass fraction. Because the large FAST beam significantly dilutes the central core, FAST alone constrains $M_{200} = 8.01^{+0.84}_{-3.42} \times 10^9\,M_\odot$ with a broad concentration range $c_{200} = 4.67^{+10.02}_{-2.13}$ (maximum-likelihood $\chi^2_{\min} = 0.42$ for $2$ degrees of freedom). Conversely, the two VLA-D core annuli yield $M_{200} = 6.64^{+1.35}_{-2.04} \times 10^9\,M_\odot$ and $c_{200} = 7.54^{+6.85}_{-2.74}$. Although both observations individually constrain the halo mass quite well, they leave the concentration largely unconstrained.

\begin{table*}
\caption{Full-covariance Bayesian NFW RELHIC model constraints for J1351+0039 ($d = 3.6\text{ Mpc}$, fiducial uniform priors).}
\label{tab:relhic_fits}
\centering
\begin{tabular}{lccccc}
\hline\hline
Dataset & $\log_{10}(M_{200}/M_\odot)$ & $M_{200}$ ($10^9\,M_\odot$) & $c_{200}$ & $N_{\mathrm{HI,intr}}(0)$ ($10^{19}\,\mathrm{cm^{-2}}$) & $\chi^2_{\min}$ ($\chi^2_{\mathrm{red}}$; dof) \\
\hline
FAST alone ($N = 5$) & $9.90^{+0.04}_{-0.24}$ & $8.01^{+0.84}_{-3.42}$ & $4.67^{+10.02}_{-2.13}$ & $2.50^{+13.16}_{-1.22}$ & $0.42$ ($0.21$; $2$) \\
VLA-D alone ($N = 2$) & $9.82^{+0.08}_{-0.16}$ & $6.64^{+1.35}_{-2.04}$ & $7.54^{+6.85}_{-2.74}$ & $4.57^{+4.54}_{-1.78}$ & $0.01$ (---; ---) \\
Joint FAST + VLA-D ($N = 7$) & $9.87^{+0.05}_{-0.06}$ & $7.49^{+0.95}_{-1.00}$ & $5.72^{+2.26}_{-1.84}$ & $3.29^{+2.21}_{-1.31}$ & $4.37$ ($1.09$; $4$) \\
\hline
\end{tabular}
\tablefoot{Reported values are posterior medians and $16\text{--}84\%$ credible intervals for three free parameters ($\log_{10} M_{200}$, $c_{200}$, and $\ln f$). The goodness-of-fit $\chi^2_{\min}$ is evaluated at the maximum-likelihood point using the full empirical radial covariance matrices.}
\end{table*}

Because it is harder to fit simultaneously both the inner column density sampled by VLA-D and the outer envelope sampled by FAST, combining both datasets in a joint fit greatly mitigates the degeneracy. The joint posterior yields $M_{200} = 7.49^{+0.95}_{-1.00} \times 10^9\,M_\odot$ and $c_{200} = 5.72^{+2.26}_{-1.84}$,\footnote{Adopting the~\citet{Haardt2012} UVB yields an equally good joint fit ($\chi^2_{\text{red}} = 1.06$) and essentially identical intrinsic central column density, while systematically shifting the inferred joint halo parameters to lower mass and circular velocity ($M_{200} = 4.80^{+0.68}_{-0.62} \times 10^9\,M_\odot$, $c_{200} = 7.07^{+2.45}_{-2.17}$, $V_{\max} = 27.1 \pm 0.4\text{ km s}^{-1}$).} achieving an excellent simultaneous fit to both datasets with a maximum-likelihood $\chi^2_{\min} = 4.37$ ($\chi^2_{\text{FAST}} = 3.68$, $\chi^2_{\text{VLA}} = 0.69$; $\chi^2_{\text{red}} = 1.09$ for $4$ degrees of freedom).\footnote{Our profiles comprise $N_{\text{FAST}} = 5$ and $N_{\text{VLA}} = 2$ annular bins ($N_{\text{tot}} = 7$) fitted with $3$ free parameters ($\log_{10} M_{200}$, $c_{200}$, $\ln f$), yielding $4$ degrees of freedom for the joint fit. In all fits, the nuisance parameter remains negligible and unconstrained ($f \lesssim 0.05$ at the 84th percentile in the joint fit, with posterior median $f \approx 0.006$).} We verified the sensitivity of our joint constraints to the concentration prior: adopting a log-uniform prior over $c_{200}\in[1.5,25.0]$ leaves the posterior virtually unchanged ($M_{200}=7.86^{+0.80}_{-1.04} \times 10^{9}\,M_{\odot}$, $c_{200}=5.00_{-1.61}^{+2.19}$), while imposing a $\Lambda$CDM log-normal prior centered on the~\citet{Ludlow2016} relation moves the posterior mildly along the mass--concentration degeneracy ridge to $M_{200}=6.50^{+0.63}_{-0.74}\times 10^{9}\,M_{\odot}$ and $c_{200}=7.93_{-1.46}^{+2.07}$ (at the same $\chi_{\mathrm{red}}^{2}=1.09$). Even under this $\Lambda$CDM-informed prior, the data continue to favor a below-average concentration at roughly the same inferred $V_{\mathrm{max}}\simeq 30\text{ km s}^{-1}$.

While the inferred virial mass sits slightly above the mass of RELHICs in the simulations of~\citet{Turini2026}, the concentration lies $\sim 2\sigma$ below the present-day median $\Lambda$CDM mass--concentration relation of~\citet{Ludlow2016} shown by the black dashed line ($\approx 2.5\sigma$ in intrinsic halo scatter, or $\approx 1.7\sigma$ combining intrinsic scatter and measurement uncertainty in quadrature). Rather than signaling a tension with $\Lambda$CDM, a lower concentration is naturally expected for RELHICs~\citep[see, e.g.,][]{Turini2026, Garcia-Bethencourt2026}, which represent a biased population of halos that assembled significantly later than typical halos of similar mass today. Indeed, as shown in Panel~(a), our joint posterior falls directly on the extrapolated RELHIC mass--concentration relation of \citet{Turini2026}, corresponding to a halo maximum circular velocity of $V_{\max} = 30.3 \pm 0.3\text{ km s}^{-1}$---matching the critical circular velocity threshold for the onset of post-reionization galaxy formation~\citep{Benitez-Llambay2020} and explaining why J13 may remain starless at present despite its substantial dark matter mass and neutral gas reservoir.

Panel~(b) of Fig.~\ref{fig:relhic_bayesian} demonstrates that the apparent factor-of-five contrast between the central column densities measured by VLA-D and FAST is naturally explained by differential beam convolution of the same underlying RELHIC gas distribution. When convolved with the VLA-D beam, the joint RELHIC model predicts an innermost-annulus column density of $1.48^{+0.31}_{-0.32} \times 10^{19}\text{ cm}^{-2}$ ($1.57^{+0.37}_{-0.36} \times 10^{19}\text{ cm}^{-2}$ at $R = 0.23\text{ kpc}$), matching the observed VLA-D core ($(1.72 \pm 0.35) \times 10^{19}\text{ cm}^{-2}$); when convolved with the larger FAST beam, the same intrinsic profile is smoothed down to $3.43^{+0.36}_{-0.46} \times 10^{18}\text{ cm}^{-2}$ ($3.65^{+0.38}_{-0.48} \times 10^{18}\text{ cm}^{-2}$ at $R = 0.52\text{ kpc}$) and reproduces the observed FAST profile out to $R \approx 4.7\text{ kpc}$.

Finally, Panel~(c) shows the reconstructed intrinsic profiles; the joint inference (purple) recovers a central \ion{H}{I} column density of $N_{\text{HI,intr}} = 3.29^{+2.21}_{-1.31} \times 10^{19}\text{ cm}^{-2}$, dropping below $10^{19}\text{ cm}^{-2}$ at $R \approx 0.66\text{ kpc}$ and reaching $\approx 10^{18}\text{ cm}^{-2}$ near $R \approx 1.5\text{ kpc}$. Integrating the reconstructed median intrinsic profile yields a total neutral hydrogen mass of $M_{\text{HI,model}}(< 5\text{ kpc}) = 4.00^{+1.07}_{-0.62} \times 10^5\,M_\odot$ (with $>95\%$ enclosed within $R \le 2\text{ kpc}$ and $\approx 1.4 \times 10^5\,M_\odot$ projected inside $R \le 0.5\text{ kpc}$, consistent within $1\sigma$ with FAST), showing that the much larger $R \sim 3\text{--}5\text{ kpc}$ footprint seen in FAST is consistent with the result of smoothing a compact ($R \lesssim 2\text{ kpc}$) hydrostatic cloud with the $2\farcm9$ FAST beam. Moreover, the best-fit RELHIC model independently predicts an \ion{H}{I} $21\text{ cm}$ line width of $W_{50,\text{th}} = 27.3\text{ km s}^{-1}$ ($\sigma_{\text{th}} = 11.6\text{ km s}^{-1}$, corresponding to an \ion{H}{I}-mass-weighted mean temperature $T \approx 1.6 \times 10^4\text{ K}$), consistent with both the VLA-D core ($29.2 \pm 5.2\text{ km s}^{-1}$) and FAST ($30.7 \pm 2.7\text{ km s}^{-1}$). Inside $R = 0.46\text{ kpc}$, the inferred NFW halo encloses $M_{\text{DM}}(< 0.46\text{ kpc}) = 1.33 \times 10^7\,M_\odot$, confirming that external thermal pressure from the surrounding ionized envelope provides the remaining confinement relative to the gravity-only estimate of Sec.~\ref{subsec:velocity}.

We thus conclude that the multi-scale \ion{H}{I} structure of J13 revealed by our joint FAST and VLA-D observations is fully consistent with a RELHIC inhabiting a dark matter halo of mass $M_{200} = 7.49^{+0.95}_{-1.00} \times 10^9\,M_\odot$ and concentration $c_{200} = 5.72^{+2.26}_{-1.84}$ ---consistent with the shallower potential depth characteristic of late-assembling dark matter halos sitting just below the threshold for galaxy formation at the present day.

Finally, our combined FAST and VLA-D constraints strongly disfavor alternative interpretations for J13. A dark-matter-free tidal debris cloud or remnant high-velocity cloud is ruled out by J13's extreme isolation ---lying $\approx 1.9\text{--}2.2\text{ Mpc}$ from the nearest massive galaxy (M64), well outside the virial radius of any host capable of inducing tidal or ram-pressure stripping--- together with its short dynamical crossing time ($t_{\text{cross}} \sim 35\text{ Myr}$), which would disperse an unbound \ion{H}{I} core of radius $R_{\text{core}} \lesssim 0.46\text{ kpc}$ on a time scale much shorter than a Hubble time. Moreover, the smooth, centrally concentrated morphology of J13 contrasts sharply with the irregular or filamentary morphologies typical of tidal \ion{H}{I} debris. Conversely, existing ground-based optical imaging from the DESI Legacy Imaging Surveys ($\mu_g \gtrsim 28.1\text{ mag arcsec}^{-2}$, $M_\star \lesssim 10^5\,M_\odot$) cannot yet rule out an extreme gas-rich ultra-faint dwarf galaxy counterpart below the survey surface-brightness limit. Pinning down the dense \ion{H}{I} core to sub-arcminute precision with our VLA-D observations now provides the exact targeting needed for deep space-based imaging with \textit{HST} or the \textit{James Webb Space Telescope (JWST)} to definitively test for a faint stellar population.

\section{Summary and Conclusions}
\label{sec:conclusions}

We have presented new VLA-D $21\text{ cm}$ observations of J13, an isolated, optically dark, neutral hydrogen-rich cloud recently discovered with FAST~\citep{Xu2026}. By combining our higher-resolution interferometric data with the single-dish FAST observations, we have characterized the multi-scale morphology, kinematics, and dark matter halo structure of the system at $d = 3.6\text{ Mpc}$. Our main findings may be summarized as follows:

\begin{enumerate}
    \item VLA-D observations independently confirm the \ion{H}{I} detection of J13, revealing a compact, marginally resolved, dispersion-dominated ($V_{\text{rot}}/\sigma_v \ll 1$) neutral gas core centered at $(\alpha, \delta)_{\text{J2000}} = 13^{\text{h}}51^{\text{m}}32\fs92,\, +00^\circ39'06\farcs9$ ($207.88716^\circ,\, +0.65191^\circ$) with a systemic velocity of $v_{\text{sys,LSRK}} = 435.4 \pm 1.1\text{ km s}^{-1}$. The core peaks at $5.1\sigma$ ($N_{\text{HI,peak}} = 2.08 \times 10^{19}\text{ cm}^{-2}$), reaches an azimuthally averaged central column density of $N_{\text{HI}} = (1.72 \pm 0.35) \times 10^{19}\text{ cm}^{-2}$, and encloses $M_{\text{HI,VLA}} = (1.07 \pm 0.18) \times 10^5\,M_\odot$ within the $3.5\sigma$ contour ($R \approx 0.5\text{ kpc}$) (peak-pixel lower limit $(1.59 \pm 0.26) \times 10^5\,M_\odot$), providing a robust centroid to guide future deep optical follow-up.
    \item Comparing the VLA-D $3.5\sigma$ core with the total FAST flux ($M_{\text{HI,FAST}} = (4.89 \pm 0.45) \times 10^5\,M_\odot$) shows that $\approx 22\text{--}33\%$ of the neutral hydrogen resides in the dense core ($R \lesssim 0.5\text{ kpc}$), while the remaining $\approx 67\text{--}78\%$ resides in a smooth, radially declining, lower-surface-brightness envelope extending intrinsically to $R \lesssim 2\text{ kpc}$ (smoothed to $R \sim 3\text{--}5\text{ kpc}$ by the $2\farcm9$ FAST beam).
    \item Using a Bayesian forward-modeling analysis~\citep{Turini2026}, we show that the factor-of-five contrast between the central column densities measured by VLA-D ($1.72 \times 10^{19}\text{ cm}^{-2}$) and FAST ($3.52 \times 10^{18}\text{ cm}^{-2}$) is naturally explained by differential beam convolution of a single spherical RELHIC in hydrostatic equilibrium with a dark matter halo and in thermal equilibrium with the cosmic ultraviolet background~\citep{Benitez-Llambay2017}. Combining both radial profiles significantly reduces the single-instrument mass--concentration degeneracy, pinning down the host NFW dark matter halo to $M_{200} = 7.49^{+0.95}_{-1.00} \times 10^9\,M_\odot$ and $c_{200} = 5.72^{+2.26}_{-1.84}$. The reconstructed intrinsic profile reaches $N_{\text{HI,intr}} = 3.29^{+2.21}_{-1.31} \times 10^{19}\text{ cm}^{-2}$, a prediction directly testable with higher-resolution VLA C-configuration observations.
    \item Although the inferred halo concentration ($c_{200} \approx 5.7$) lies $\sim 2\sigma$ below the present-day mean $\Lambda$CDM mass--concentration relation for average field halos~\citep{Ludlow2016}, it falls directly on the extrapolated mass--concentration relation predicted for simulated starless RELHICs~\citep{Turini2026}. This low concentration yields $V_{\max} = 30.3 \pm 0.3\text{ km s}^{-1}$ ---sitting near or just below the critical threshold for post-reionization galaxy formation~\citep{Benitez-Llambay2020}--- suggesting the possibility that the system is starless despite its substantial dark matter mass and neutral gas reservoir.
\end{enumerate}

Taken together, and building on the work by~\citet{Xu2026}, our joint FAST and VLA observations establish J13 as the most compelling example to date of a field RELHIC ---free from perturbations that complicate the interpretation of other leading candidates~\citep{Benitez-Llambay2024, Zhou2026, Chen2026}. With its dense \ion{H}{I} core now pinned down to sub-arcminute precision, J13 is an ideal target for deep space-based optical imaging (e.g., with \textit{HST} or \textit{JWST}) to push stellar mass limits orders of magnitude below the DESI Legacy Survey threshold ($M_\star \ll 10^5\,M_\odot$), offering a clean benchmark for testing $\Lambda$CDM structure formation at the boundary between dark and luminous halos, and pursuing astrophysical constraints on the elusive nature of the dark matter particle.

\begin{acknowledgements}
ABL acknowledges support by the Italian Ministry for Universities (MUR) program “Dipartimenti di Eccellenza 2023-2027” within the Centro Bicocca di Cosmologia Quantitativa (BiCoQ), and support by UNIMIB’s Fondo Di Ateneo Quota Competitiva (project 2024-ATEQC-0050). JLX acknowledges support by the National Natural Science Foundation of China (Grant No. 12373001). The National Radio Astronomy Observatory and Green Bank Observatory are facilities of the U.S. National Science Foundation operated under cooperative agreement by Associated Universities, Inc. 
\end{acknowledgements}

\bibliographystyle{aa}
\bibliography{bibliography}

\end{document}